\documentclass[12pt]{article}

\usepackage[a4paper,left=20mm,right=15mm,top=15mm,bottom=15mm]{geometry}
\usepackage{graphics}
\usepackage{amsmath}
\usepackage{epsfig}
\usepackage{cite}
\usepackage{xcolor}
\usepackage[unicode]{hyperref}
\newcommand{\bea}{\begin{eqnarray}}
\newcommand{\eea}{\end{eqnarray}}
\newcommand{\be}{\begin{equation}}
\newcommand{\ee}{\end{equation}}

\newcommand{\ar}{a_s}

\title{On low $Q^2$ values of Bjorken sum rule with analytic coupling}

\author{I.R. Gabdrakhmanov$^{1}$, N.A Gramotkov$^{1,2}$, A.V.~Kotikov$^{1}$,  O.V.~Teryaev$^{1}$,\\ D.A. Volkova$^{1,3}$  and I.A.~Zemlyakov$^{4}$}

\begin{document}

\maketitle

\vspace{-0.5cm}
\begin{center}
{\it $^{1}$Joint Institute for Nuclear Research, 141980 Dubna, Moscow region, Russia}\\
 {\it $^{2}$ Moscow State University,
    119991, Moscow, Russia}\\
{\it $^3$Dubna State University,
  141980 Dubna, Moscow Region, Russia}\\
{\it $^4$Tomsk State University,
  634010 Tomsk,
  Russia}\\

\end{center}


\begin{center}

{\bf Abstract }

\end{center}

\indent
We present the results obtained in Refs. \cite{Gabdrakhmanov:2023rjt,Gabdrakhmanov:2024bje} for the polarized Bjorken sum rule at low $Q^2$ in the framework of analytic QCD.
To satisfy the photoproduction limit and account for
 the  Gerasimov-Drell-Hearn and Burkhardt-Cottingham sum rules, in \cite{Gabdrakhmanov:2024bje} 
 a new representation of the perturbative contribution to the polarized Bjorken sum rule was developed.

\section{Introduction}

The polarized Bjorken sum rule (BSR)  $\Gamma^{p-n}_1(Q^2)$ \cite{Bjorken:1966jh}
is defined as the difference between the proton and neutron polarized
structure functions $g_1^{p}$ and $g_1^{n}$, integrated over the full range of $x$
\be
\Gamma_1^{p-n}(Q^2)=\int_0^1 \, dx\, \bigl[g_1^{p}(x,Q^2)-g_1^{n}(x,Q^2)\bigr].
\label{Gpn} 
\ee

This quantity can be expressed as
\be
\Gamma_1^{p-n}(Q^2)=
\frac{g_A}{6} \, \bigl(1-D_{\rm BS}(Q^2)\bigr) +\frac{\hat{\mu}_4 M^2}{Q^{2}+M^2} \, ,
\label{Gpn.mOPE} 
\ee
where $g_A$=1.2762 $\pm$ 0.0005 \cite{PDG20} is the axial charge of the nucleon, $(1-D_{BS}(Q^2))$ is the leading-twist (or twist-two)
contribution and the term $\sim \hat{\mu}_4$ is the so-called the "massive" twist-four representation.
We use this form because we are particularly interested in the region of very small $Q^2$.
Note that the values of $\hat{\mu}_4$ and $M^2$ are free parameters that must be set based on experimental data.
\footnote{The values of $\hat{\mu}_4$ and $M^2$ were given in \cite{Ayala:2017uzx}
in different analytic QCD models.}

Up to the $k$-th order in perturbation theory (PT), the twist-two contribution is given by
\be
D^{(1)}_{\rm BS}(Q^2)=\frac{4}{\beta_0} \, a^{(1)}_s,~~D^{(k\geq2)}_{\rm BS}(Q^2)=\frac{4}{\beta_0} \, a^{(k)}_s\left(1+\sum_{m=1}^{k-1} d_m \bigl(a^{(k)}_s\bigr)^m
\right)\,,
\label{DBS} 
\ee
where $d_1$, $d_2$ and $d_3$ are known from exact calculations \cite{Baikov:2010je}.
The exact value of $d_4$ is unknown, but it was estimated in \cite{Ayala:2022mgz}.

Following \cite{Cvetic:2006mk}, we introduce here the derivatives (in the $k$ order of PT)
\be
\tilde{a}^{(k)}_{n+1}(Q^2)=\frac{(-1)^n}{n!} \, \frac{d^n a^{(k)}_s(Q^2)}{(dL)^n},~~a^{(k)}_s(Q^2)=\frac{\beta_0 \alpha^{(k)}_s(Q^2)}{4\pi}=\beta_0\,\overline{a}^{(k)}_s(Q^2),
\label{tan+1}
\ee
which play a key role in the construction of analytic QCD, although the perturbative coupling still has a
Landau pole. 
Hereafter, $\beta_0$ denotes the first coefficient of the QCD $\beta$-function:
\be
\beta(\overline{a}^{(k)}_s)=-{\left(\overline{a}^{(k)}_s\right)}^2 \bigl(\beta_0 + \sum_{i=1}^k \beta_i {\left(\overline{a}^{(k)}_s\right)}^i\bigr),
\label{bQCD}
\ee
where $\beta_i$ are known up to $k=4$ \cite{Baikov:2008jh}.

The series of derivatives $\tilde{a}_{n}(Q^2)$ can be used as an analogue of a power series in $\ar$, as demonstrated numerically
in Ref. \cite{Kotikov:2022swl}. Although each derivative lowers the power of $\ar$, it also generates an
additional $\beta$-function and therefore an additional factor of $\ar^2$.
According to the definition in Eq. (\ref{tan+1}), the LO expressions for $\tilde{a}_{n}$ and $\ar^{n}$ are identical. Beyond LO, there is
a one-to-one correspondence between
$\tilde{a}_{n}$ and $\ar^{n}$, established in \cite{Cvetic:2006mk,Cvetic:2010di} and extended to the
fractional case  in Ref. \cite{GCAK}.

Replacing powers of the coupling with its derivatives, we obtain
\be
D^{(1)}_{\rm BS}(Q^2)=\frac{4}{\beta_0} \, \tilde{a}^{(1)}_1,~~D^{(k\geq2)}_{\rm BS}(Q^2)=
\frac{4}{\beta_0} \, \left(\tilde{a}^{(k)}_{1}+\sum_{m=2}^k\tilde{d}_{m-1}\tilde{a}^{(k)}_{m}
\right),
\label{DBS.1} 
\ee
where
\bea
&&\tilde{d}_1=d_1,~~\tilde{d}_2=d_2-b_1d_1,~~\tilde{d}_3=d_3-\frac{5}{2}b_1d_2-\bigl(b_2-\frac{5}{2}b^2_1\bigr)\,d_1,\nonumber \\
&&\tilde{d}_4=d_4-\frac{13}{3}b_1d_3 -\bigl(3b_2-\frac{28}{3}b^2_1\bigr)\,d_2-\bigl(b_3-\frac{22}{3}b_1b_2+\frac{28}{3}b^3_1\bigr)\,d_1
\label{tdi} 
\eea
and $b_i=\beta_i/\beta_0^{i+1}$.

For three active quark flavors ($f=3$), as assumed throughout this paper, we have
\footnote{
  The coefficients $\beta_i$ of the QCD $\beta$-function (\ref{bQCD})
  and, consequently, the coupling $\alpha_s(Q^2)$ itself depend on the number $f$ of active quark flavors, and each new
  quark enters/exits the game at a certain threshold $Q^2_f$ in accordance with \cite{Chetyrkin:2005ia}.
}
\bea
&&d_1=1.59,~~d_2=3.99,~~d_3=15.42~~d_4=63.76, \nonumber \\ 
&&\tilde{d}_1=1.59,~~\tilde{d}_2=2.73,
~~\tilde{d}_3=8.61,~~\tilde{d}_4=21.52 \, ,
\label{td123} 
\eea
Thus, the coefficients in the derivative expansion are slightly smaller.

In MA QCD, the results (\ref{Gpn.mOPE}) become as follows
\be
\Gamma_{\rm{MA},1}^{p-n}(Q^2)=
\frac{g_A}{6} \, \bigl(1-D_{\rm{MA,BS}}(Q^2)\bigr) +\frac{\hat{\mu}_{\rm{MA},4}M^2}{Q^{2}+M^2},~~
\,,
\label{Gpn.MA} 
\ee
where the perturbative part $D_{\rm{BS,MA}}(Q^2)$
takes
the same form, however, with analytic couplant $\tilde{A}^{(k)}_{\rm MA,\nu}$ (the corresponding expressions 
are taken from \cite{Kotikov:2022sos})
\be
D^{(1)}_{\rm MA,BS}(Q^2)=\frac{4}{\beta_0} \, A_{\rm MA}^{(1)},~~
D^{k\geq2}_{\rm{MA,BS}}(Q^2) =\frac{4}{\beta_0} \, \Bigl(A^{(1)}_{\rm MA}
+ \sum_{m=2}^{k} \, \tilde{d}_{m-1} \, \tilde{A}^{(k)}_{\rm MA,\nu=m} \Bigr)\,.
\label{DBS.ma} 
\ee

\section{Results}

\begin{figure}[t]
\centering
\includegraphics[width=0.68\textwidth]{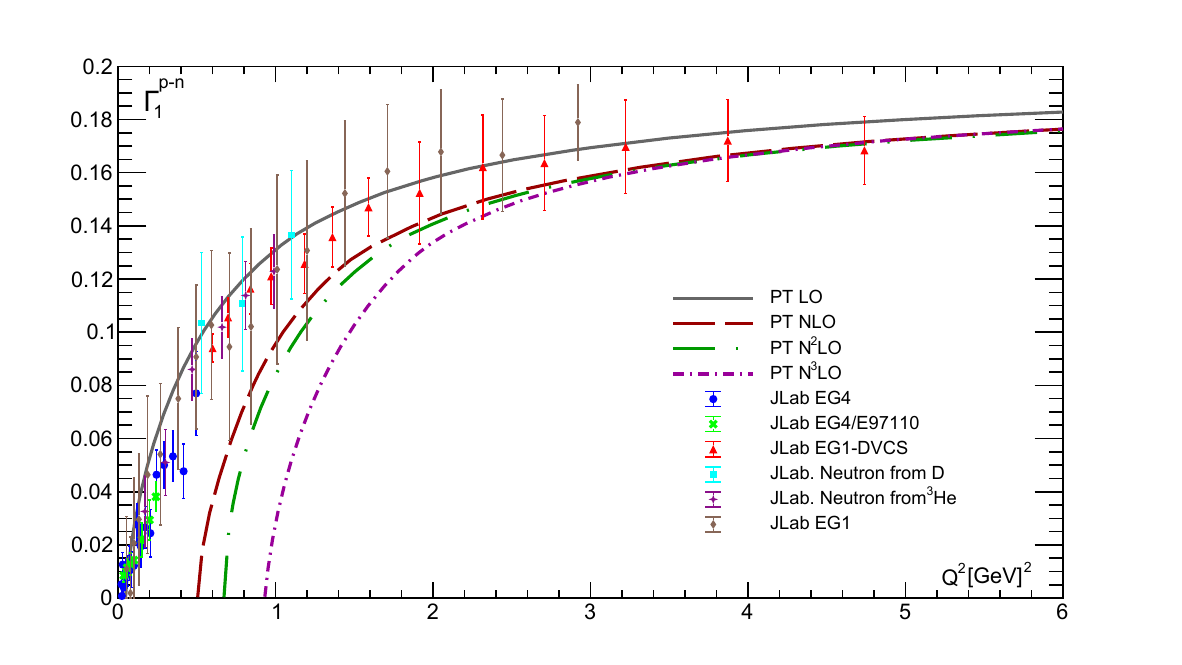}
\caption{
  \label{fig:PT}
  The results for $\Gamma_1^{p-n}(Q^2)$ in the first  four
  orders of PT.
    }
\end{figure}

\begin{figure}[t]
\centering
\includegraphics[width=0.68\textwidth]{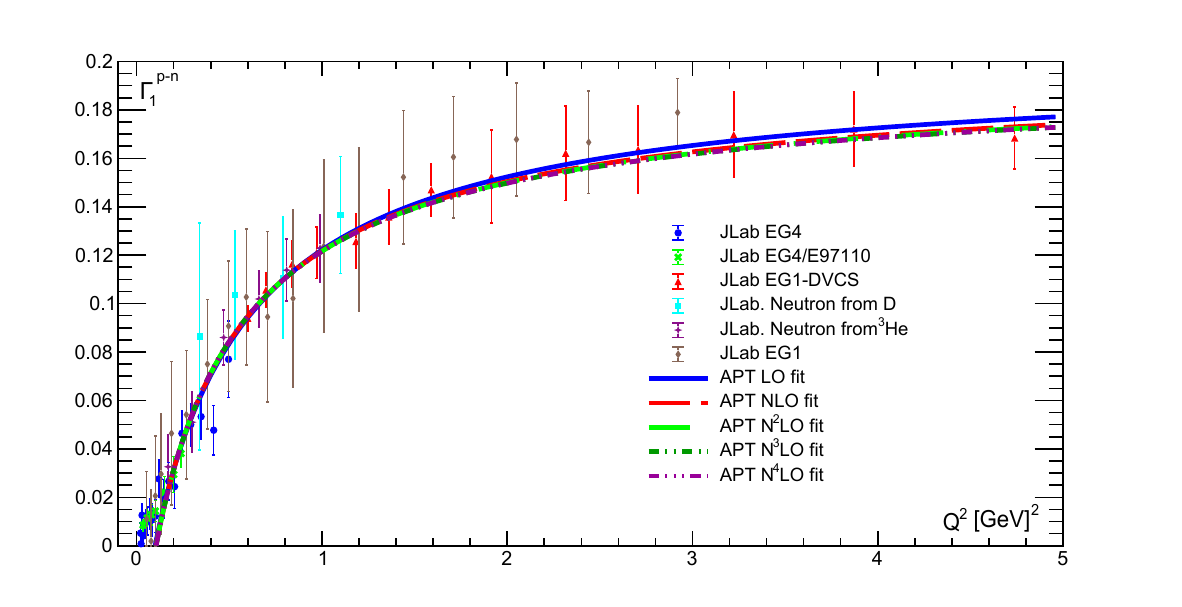}
\caption{
  \label{fig:APT}
  The results for $\Gamma_1^{p-n}(Q^2)$ in the first  four
  orders of APT.
    }
\end{figure}

\begin{figure}[t]
\centering
\includegraphics[width=0.68\textwidth]{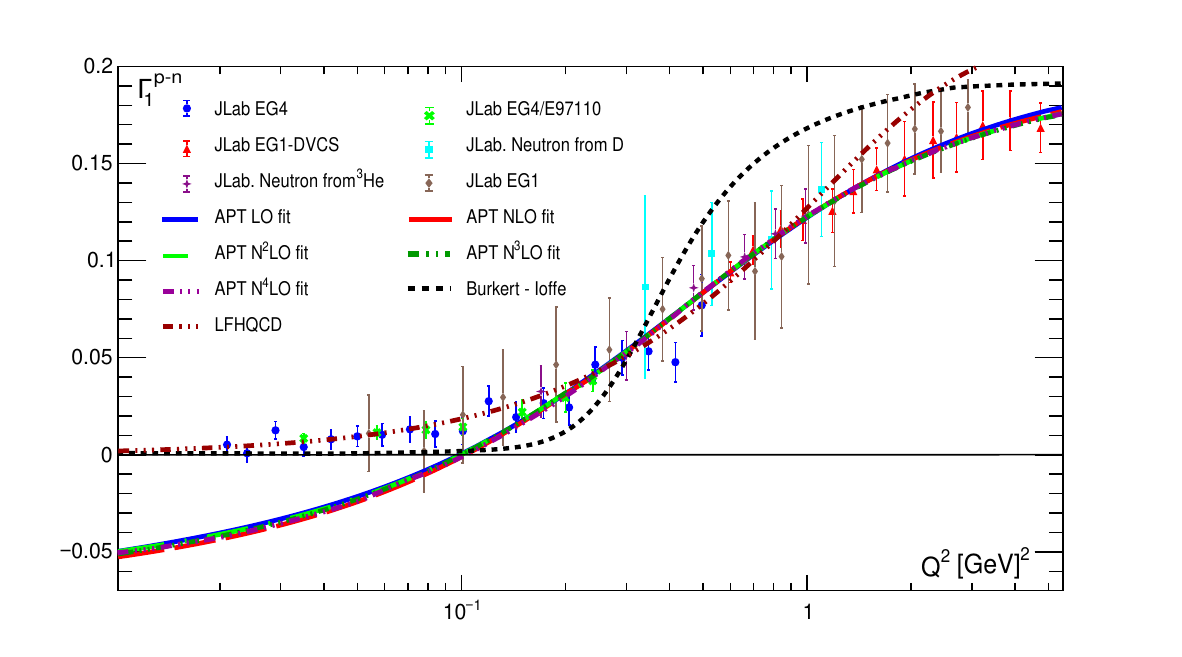}
\caption{
  \label{fig:APTHT}
  As in
  Fig. \ref{fig:APT}. 
}
\end{figure}

The results of the fits to the experimental data, using statistical uncertainties only, are shown in Figs. \ref{fig:PT} and \ref{fig:APT}.
In the fits, we use $Q^2$-independent parameters $M^2$ and $\hat{\mu}_4$, together with the twist-two contributions given in Eqs. (\ref{DBS.1}) and (\ref{DBS.ma})
for conventional PT and APT, respectively.

As can be seen in Fig. \ref{fig:PT}, the results obtained with the conventional coupling are very poor, except at LO.
Moreover, the discrepancy increases with the order of PT (see also
\cite{Pasechnik:2008th,Khandramai:2011zd,Ayala:2017uzx} for similar analyses).
The LO results describe the experimental data relatively well because $\Lambda_{\rm LO}$ is considerably smaller than the other $\Lambda_i$ values, and
the disagreement with the data appears only at lower values of $Q^2$ (see Fig. \ref{fig:low1} below).
Thus, using  the ``massive'' twist-four form (\ref{Gpn.mOPE}) does not improve these results, because at
$Q^2 \to \Lambda_i^2$ ordinary  couplings become singular, which leads to large and negative results for
the twist-two part (\ref{DBS}). Thus, as the PT order increases,
the couplings become singular at progressively higher values of $Q^2$, and the BSR consequently becomes negative at progressively higher values of $Q^2$.

By contrast, our results at different APT orders are practically equivalent: the corresponding curves become
indistinguishable as $Q^2$ approaches zero and differ only slightly elsewhere.
As can be seen in Fig. \ref{fig:APT}, the quality of the fits is quite high.

\subsection{Low  $Q^2$ values}

\begin{figure}[t]
\centering
\includegraphics[width=0.68\textwidth]{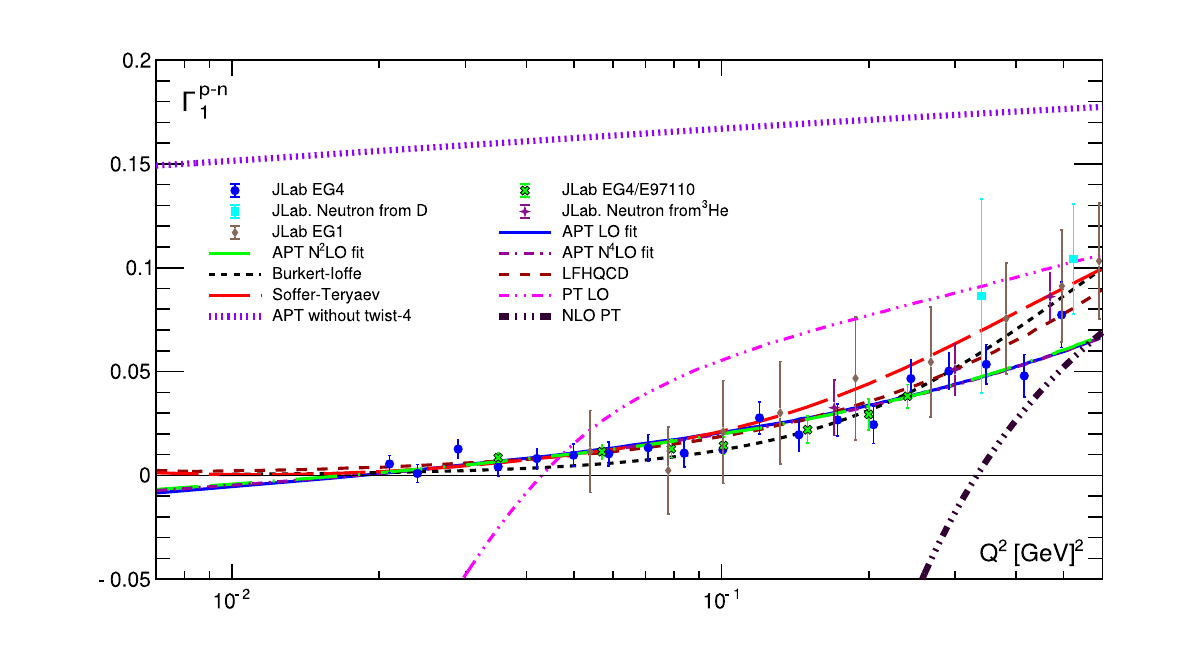}
\caption{
  \label{fig:low}
As in Fig. \ref{fig:APT} but
but for fits to the experimental data restricted to $Q^2 < 0.6$ GeV$^2$
}
\end{figure}

The full picture, however, is much more complex than shown in Fig. \ref{fig:APT}.
The APT fit curves become negative at very low values of $Q^2$, namely, for $Q^2 < 0.1$ GeV$^2$ (see Fig. \ref{fig:APTHT}).
Thus, the good fit quality is largely due to the agreement with the experimental data at $Q^2 > 0.2$ GeV$^2$.
The situation improves significantly when we compare our results with the experimental data for $Q^2 < 0.6$ GeV$^2$
(see Fig. \ref{fig:low} and \cite{Gabdrakhmanov:2023rjt,Gabdrakhmanov:2024bje}).

Figure \ref{fig:low} also shows the contributions from conventional PT at the first two orders. The LO and NLO predictions are in very poor agreement
with the experimental data. As noted above, the agreement becomes even worse at higher orders,
so those results are not shown. The purple curve highlights the key role of
the twist-four contribution
(see also \cite{Khandramai:2011zd,Kataev:2005ci}
and the discussions therein).
Excluding this contribution, the value of $\Gamma_1^{p-n}(Q^2)$ is about 0.16, which is very far from the experimental data.

For $Q^2\leq 0.3$ GeV$^2$, we also find good agreement with phenomenological models such as 
LFHQCD \cite{Brodsky:2014yha} and Burkert--Ioffe model \cite{Burkert:1992tg}.
At larger values of $Q^2$, our results lie below the phenomenological-model predictions and, for $Q^2\geq 0.5$ GeV$^2$, below the experimental data.

Nevertheless, despite the very good agreement with the experimental data for $Q^2 < 0.6$ GeV$^2$,
our results for $\Gamma_{\rm{MA},1}^{p-n}(Q^2)$ take negative unphysical values when $Q^2 <$0.02 GeV$^2$. 
This behavior can be understood by examining photoproduction in APT, which we discuss in the next subsection.

\subsection{ Photoproduction }

To understand the problem, $\Gamma_{\rm{MA},1}^{p-n}(Q^2\- 0)<0$, shown above, consider the photoproduction case.
  In the $k$-th order of analytic QCD
  \be
  A^{(k)}_{\rm MA}(Q^2=0)\equiv \tilde{A}^{(k)}_{{\rm MA},m=1}(Q^2=0)=1,~~ \tilde{A}^{(k)}_{{\rm MA},m}(Q^2=0)=0,~~\mbox{when}~~m>1
\label{Akm} 
\ee
  and therefore
  \be
D_{\rm MA,BS}(Q^2=0)=\frac{4}{\beta_0} 
~~\mbox{and, hence,}~~
\Gamma_{\rm{MA},1}^{p-n}(Q^2=0)=
\frac{g_A}{6} \, \bigl(1-\frac{4}{\beta_0}\bigr) +\hat{\mu}_{\rm{MA},4}
\,.
\label{Gpn.MA.Q0} 
\ee
The requirement that the cross section remain finite in the real-photon limit implies \cite{Teryaev:2013qba}
\be
\Gamma_{\rm{MA},1}^{p-n}(Q^2=0)=0
~~\mbox{and, thus,}~~
\hat{\mu}^{php}_{\rm{MA},4}=-\frac{g_A}{6} \, \bigl(1-\frac{4}{\beta_0}\bigr).
\label{mu.GDH} 
\ee
For $f=3$, we have
\be 
\hat{\mu}^{php}_{\rm{MA},4}=-0.118
~~\mbox{and, hence,}~~
|\hat{\mu}^{php}_{\rm{MA},4}|< |\hat{\mu}_{\rm{MA},4}|,
\label{mu.GDH} 
\ee
shown in Table I of \cite{Gabdrakhmanov:2024bje}.

Thus, our approaches do not satisfy the requirement of a finite cross section in the real-photon limit.
This violation leads to negative values of $\Gamma_{\rm{MA},1}^{p-n}(Q^2\to 0)$.
This violation is less pronounced for the data set
with $Q^2\leq 0.6$GeV$^2$, where the values  obtained for
$|\hat{\mu}_{\rm  MA,4}|$ are significantly  less than the values  obtained in
the case of experimental data with $Q^2\leq 5$GeV$^2$ (see Figs. 3 and 4).

\subsection{ Gerasimov-Drell-Hearn and Burkhardt-Cottingham sum rules}

We now plan to refine our analysis by
taking into account the ``massive'' twist-six term, similar to the twist-four shown in Eq. (\ref{Gpn.mOPE}).

We also impose the Gerasimov-Drell-Hearn (GDH) and Burkhardt-Cottingham (BC) sum rules, which give
(see \cite{Teryaev:2013qba,Soffer:1992ck,Pasechnik:2010fg})
  \be
  \frac{d}{dQ^2} \Gamma_{\rm{MA},1}^{p-n}(Q^2=0)= G,~~G=\frac{\mu^2_n-(\mu_p-1)^2}{8M_p^2}=0.0631\,,
  \label{GDH} 
\ee
where $\mu_n=-1.91$ and $\mu_p=2.79$ are the magnetic moments of the proton and neutron, respectively,
and $M_p$ = 0.938 GeV is the mass of the nucleon. Note that the value of $G$ is small.

According to the definition (\ref{tan+1}), we have that 
\be
Q^2\frac{d}{dQ^2} \tilde A_n(Q^2) \sim \tilde A_{n+1}(Q^2)\,~~\mbox{and}~~
Q^2\frac{d}{dQ^2}  \tilde A_n(Q^2\to 0) \to 0\,,~~
\frac{d}{dQ^2}  \tilde A_n(Q^2\to 0) \to \infty \,.
  \label{AnQ0}  
\ee

Thus, after differentiating $\Gamma_{\rm{MA},1}^{p-n}(Q^2)$ with respect to $Q^2$, each term in $D_{\rm MA,BS}(Q^2)$
becomes divergent as $Q^2 \to 0$.
To ensure that the left-hand side of Eq. (\ref{GDH}) remains finite as $Q^2 \to 0$,
we assume a relation between the twist-two and twist-four contributions.
This leads to the additional term 
\be
-\frac{g_A}{6}\,D_{\rm MA,BS}(Q^2) +  \frac{\hat{\mu}_{\rm{MA},4}M^2}{Q^{2}+M^2}\,D_{\rm MA,BS}(Q^2)\,,
  \label{DD} 
  \ee  
which can be done to be regular at $Q^2 \to 0$.

The form (\ref{DD}) suggests the following idea of modifying  $\Gamma_{\rm{MA},1}^{p-n}(Q^2)$ in (\ref{Gpn.MA}):
\be
\Gamma_{\rm{MA},1}^{p-n}(Q^2)=
\, \frac{g_{A}}{6} \, \bigl(1-D_{\rm{MA,BS}}(Q^2) \cdot \frac{Q^2}{Q^2+M^2}\bigr) +
\frac{\hat{\mu}_{\rm{MA},4}M^2}{Q^{2}+M^2}+\frac{\hat{\mu}_{\rm{MA},6}M^4}{(Q^{2}+M^2)^2},~~
\label{Gpn.MAn} 
\ee
where we have added the ``massive'' twist-six contribution.

The requirement of a finite cross section in the real-photon limit now gives \cite{Teryaev:2013qba}
\be
\Gamma_{\rm{MA},1}^{p-n}(Q^2=0)=0=\frac{g_{A}}{6}+\hat{\mu}_{\rm{MA},4}+\hat{\mu}_{\rm{MA},6}\,
\label{Gpn.MAnQ0} 
\ee
and therefore
\be
\hat{\mu}_{\rm{MA},4}+\hat{\mu}_{\rm{MA},6}=-\frac{g_{A}}{6} \approx - 0.21205
\label{Gpn.MAnQ0.1} 
\ee

From Eq. (\ref{Gpn.MAn}) and the condition (\ref{GDH}), we obtain
\be
-\frac{g_{A}}{6}\cdot \frac{D_{\rm{MA,BS}}(Q^2=0)}{M^2} -\frac{\hat{\mu}_{\rm{MA},4}}{M^2}-2\frac{\hat{\mu}_{\rm{MA},6}}{M^2}=G\,,
\label{Gpn.MAnQ0.2} 
\ee
where $D_{\rm{MA,BS}}(Q^2=0)=4/\beta_0$ (see Eq. (\ref{Gpn.MA.Q0})).

Using $f=3$ (i.e. $\beta_0=9$),
we have 
\be
\hat{\mu}_{\rm{MA},4}+2\hat{\mu}_{\rm{MA},6} =-G\,M^2-\frac{2g_{A}}{3\beta_0} 
\approx -G\,M^2- 0.0945.
\label{Gpn.MAnQ0.3} 
\ee

Combining the results (\ref{Gpn.MAnQ0}) and (\ref{Gpn.MAnQ0.3}), we get the following results:
\bea
&&\hat{\mu}_{\rm{MA},6} =-G\,M^2+\frac{5g_{A}}{54}= -G\,M^2+0.1182,\nonumber \\
&&\hat{\mu}_{\rm{MA},4} = -\frac{g_{A}}{6} -\hat{\mu}_{\rm{MA},6}= G\,M^2-\frac{7g_{A/V}}{27}=  G\,M^2-0.3309\,.
\label{Gpn.MAnQ0.4} 
\eea
Since the value of $G$ is small, then $\hat{\mu}_{\rm{MA},4}<0$ and $\hat{\mu}_{\rm{MA},6} \approx -0.36\hat{\mu}_{\rm{MA},4}>0$.

\begin{figure}[t]
\centering
\includegraphics[width=0.68\textwidth]{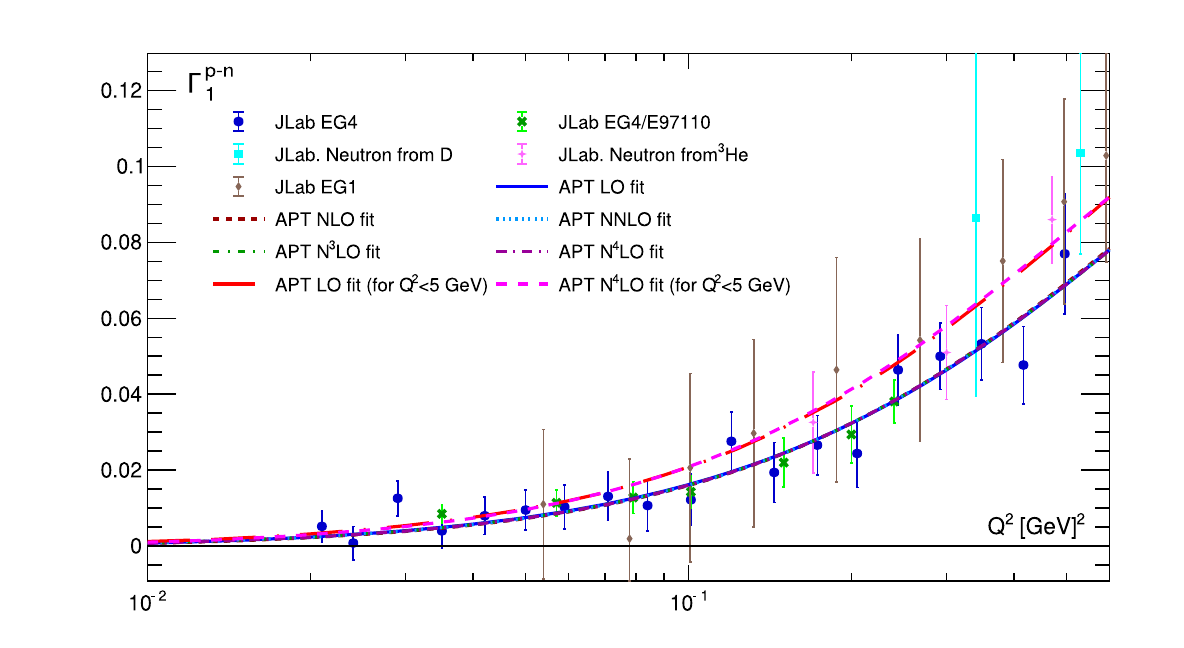}
\caption{
  \label{fig:low1}
   The results for $\Gamma_1^{p-n}(Q^2)$ (\ref{Gpn.MAn})
  in the first four orders of APT with
  $Q^2<$0.6 GeV$^2$
}
\end{figure}

The fits based on the theoretical expression in Eq. (\ref{Gpn.MAn}), with $\hat{\mu}_{\rm{MA},4}$ and
$\hat{\mu}_{\rm{MA},6}$ given by Eq. (\ref{Gpn.MAnQ0.4}),
are shown in Fig. \ref{fig:low1}. They are in good agreement with the experimental data and satisfy the correct
photoproduction limit, $\Gamma_{\rm{MA},1}^{p-n}(Q^2=0)=0$.

\section{Conclusions}

We have presented the results of \cite{Gabdrakhmanov:2023rjt,Gabdrakhmanov:2024bje}, where the Bjorken sum rule
$\Gamma_{1}^{p-n}(Q^2)$ was considered in the framework of conventional and analytic QCD for the first 4 orders of PT.
The results obtained in conventional QCD are inconsistent with the experimental data. At some values of $Q^2$, the PT predictions become negative because the high-order corrections are large and enter the twist-two contribution with a negative sign.
Analytic QCD, by contrast, gives good agreement with the experimental data.

Investigating the behavior at low $Q^2$ values in \cite{Gabdrakhmanov:2024bje}, we found that there is a discrepancy between the results obtained in
fits using analytical QCD for photoproduction. 
The results of fits extended to low  $Q^2$ values lead to negative values for the Bjorken sum rule: $\Gamma_{\rm{MA},1}^{p-n}(Q^2\to 0)<0$.
It contradicts the finiteness of the cross section in the real-photon limit, which corresponds to $\Gamma_{\rm{MA},1}^{p-n}(Q^2\to 0) =0$.

To solve the problem, in \cite{Gabdrakhmanov:2024bje} we considered a small modification of the results for $\Gamma_{\rm{MA},1}^{p-n}(Q^2)$.
When using it, we found a good agreement with experimental data on the Bjorken sum rule
$\Gamma_{\rm{MA},1}^{p-n}(Q^2)$, as well as with its $Q^2 \to 0$ limit, that is, with photoproduction.

{\bf Acknowledgments}~~
One of us (A.V.K.) was supported in part by the Russian Science Foundation grant
No. 25-22-00576.
I.A.Z. was supported by the Fellowship ANID Beca de Doctorado Nacional No. 21250067.

\end{document}